\documentclass[superscriptaddress, reprint, amsmath, amssymb, aps, pra, floatfix]{revtex4-2}

\usepackage{graphicx}
\usepackage{xcolor}
\usepackage{hyperref}
\usepackage{orcidlink}
\usepackage{amsthm}
\newtheorem{thm}{Theorem}

\hypersetup{
    colorlinks=true,
    linkcolor=blue,
    filecolor=magenta,
    urlcolor=magenta,
}

\newif\ifshowchanges
\showchangestrue
\ifshowchanges
  
  \newcommand{\del}[1]{\textcolor{gray}{[\textit{deleted:} #1]}}
\else
  
  \newcommand{\del}[1]{}
\fi

\newcommand{\KAN}{\mathrm{KAN}}

\begin{document}


\title{Beyond Pair Correlations: Compact and Interpretable Neural Wave Functions for Bose Fluids from Kolmogorov–Arnold Networks}

\author{Mykola Luhanko\orcidlink{0000-0002-6478-0419}}
\email{mykola.luhanko@physik.uzh.ch}
\affiliation{Education and Research Institute ``School of Physics and Technology'', Karazin Kharkiv National University, Svobody Square 4, 61022 Kharkiv, Ukraine}
\affiliation{Haiqu, Inc., 95 Third Street, San Francisco, CA 94103, USA}
\affiliation{Department of Physics, University of Zürich, 8057 Zürich, Switzerland}

\author{Illia Lukin\orcidlink{0000-0002-8133-2829}}
\email{illya.lukin11@gmail.com}
\affiliation{Haiqu, Inc., 95 Third Street, San Francisco, CA 94103, USA}
\affiliation{Akhiezer Institute for Theoretical Physics, NSC KIPT, Akademichna 1, 61108 Kharkiv, Ukraine}

\author{Denys I. Bondar\orcidlink{0000-0002-3626-4804}}
\email{dbondar@tulane.edu}
\affiliation{Department of Physics and Engineering Physics,
  Tulane University, New Orleans, Louisiana 70118, USA}

\author{Andrii G. Sotnikov\orcidlink{0000-0002-3632-4790}}
\email{a\_sotnikov@kipt.kharkov.ua}
\affiliation{Akhiezer Institute for Theoretical Physics, NSC KIPT,
  Akademichna 1, 61108 Kharkiv, Ukraine}
\affiliation{Education and Research Institute ``School of Physics and
  Technology'', Karazin Kharkiv National University,
  Svobody Square 4, 61022 Kharkiv, Ukraine}

\begin{abstract}
We introduce a Kolmogorov--Arnold Network (KAN) enhanced Deep Sets neural quantum state (NQS) for interacting bosons in continuous space with periodic boundary conditions. The ansatz enforces bosonic permutation symmetry via a Deep Sets architecture acting on periodically embedded pairwise coordinate differences, parametrizes the resulting functions with learnable KAN layers, and incorporates an analytic cusp prefactor to capture the nonanalytic short-distance behavior imposed by singular interactions. 
We benchmark this ansatz against a Jastrow baseline across a physically complementary set of Hamiltonians: short-range Gaussian pair interactions in one, two, and three spatial dimensions; the integrable Calogero--Sutherland model with a singular long-range core; and an irreducible three-body Gaussian interaction. 
The KAN--NQS ansatz reproduces near-exact energies and pair-correlation functions for the Gaussian and Calogero--Sutherland benchmarks, validated against exact diagonalization and the exact analytical ground-state energy, respectively. 
For interactions with many-body character, most notably the three-body potential, it achieves systematically lower variational energies and reduced local-energy variance relative to a parameter-matched Jastrow ansatz, demonstrating that the KAN architecture captures correlations beyond the pair-product level.
\end{abstract}

\date{\today}
\maketitle

\section{Introduction}\label{sec:intro}

Understanding the ground-state properties of strongly correlated bosonic systems in continuous space is one of the central challenges in quantum many-body physics.
From a theoretical standpoint, the complexity arises from the exponential growth of the Hilbert space with particle number and from the nontrivial many-body correlations that characterize the ground state whenever interactions are strong or long-ranged.
From an experimental perspective, ultracold atomic gases in optical traps and lattices provide a clean and tunable realization of such systems, with interaction strengths, densities, and dimensionalities that can all be varied in a controlled way~\cite{Bloch2012,Bloch2008}.
In particular, the pair-correlation function $g^{(2)}(r)$ is directly measurable in modern cold-atom experiments through time-of-flight imaging~\cite{Greiner2002} and noise-correlation spectroscopy~\cite{Altman2004,Folling2005}. These experimental techniques extract spatial density-density correlations from the expanding cloud released from the trap, providing quantitative information about the microscopic structure of the many-body state: the depth and width of the short-range repulsion hole, the oscillatory long-range order in one-dimensional systems, and the clustering induced by attractive interactions. 

The ability to benchmark theoretical wave functions against physical observables makes continuous-space bosonic systems an ideal testing ground for novel variational methods.
Despite significant progress in quantum Monte Carlo~\cite{Ceperley} and tensor-network approaches in continuum~\cite{Haegeman_2013}, the reliable description of strongly correlated bosons across different spatial dimensions and interaction regimes from a single, unified variational ansatz remains an open problem. This becomes even more severe when many-body correlations extend beyond the standard pair-product (Jastrow) level.
Neural quantum states (NQS)~\cite{carleo2017nqs}, which parameterize the wave function as a neural network optimized within variational Monte Carlo, have emerged as a promising route toward this goal, owing to their systematic expressivity and their demonstrated ability to capture highly entangled states in diverse quantum systems \cite{pescia2022periodic,Kim2024,Lange2024}.

Established methods for continuous-space bosons broadly fall into four classes. Jastrow-type wave functions~\cite{jastrowmany,mcmillan,Ceperley} encode correlations through products of optimized pair factors and are physically transparent: for the Calogero--Sutherland model, they yield the exact ground state~\cite{Sutherland1971}, and for liquid helium, they form the basis of state-of-the-art diffusion Monte Carlo calculations~\cite{Ceperley}. 
Their fundamental limitation, however, is that the wave function is restricted to a pair-product form, which cannot straightforwardly represent irreducible many-body correlations when those become important. Diffusion Monte Carlo (DMC)~\cite{Ceperley} overcomes the expressivity limitation by propagating configurations in imaginary time, yielding numerically exact ground-state energies for bosons without a sign problem; but it provides limited access to off-diagonal observables and is computationally expensive for large systems or anisotropic geometries. 
Continuous matrix product states (cMPS)~\cite{Verstraete2010, Haegeman_2013} provide a systematic field-theoretic variational ansatz that is especially natural in one spatial dimension, but they become difficult to extend to two or three dimensions or to systems where one wants a unified treatment across dimensionalities. 
Neural quantum states~\cite{carleo2017nqs,Lange2024}, which parametrize the wave function as a neural network optimized within variational Monte Carlo, have recently been extended to continuous-space periodic systems~\cite{pescia2022periodic}. These currently look competitive with DMC for helium and Gaussian-core boson benchmarks, while offering systematic control of the variational bias. Despite this progress, standard multilayer-perceptron (MLP) based NQS face two persistent difficulties in the continuous-space setting that motivate the present work.

The first limitation concerns short-distance singularities. When the interaction potential diverges as two particles approach each other, the kinetic and potential contributions to the local energy are individually singular; they cancel only if the wave function satisfies the Kato cusp conditions~\cite{Kato_cusp}, i.e., it must develop a nonanalytic power-law behavior at particle coincidence. A smooth MLP with analytic activation functions does not reproduce this structure automatically. 
In the absence of an explicit physics-informed prefactor, the network is forced to approximate a non-analytic feature with smooth basis functions, which drives up the local-energy variance and destabilizes stochastic optimization~\cite{Martyn_2023,pescia2022periodic}. 
The second limitation is structural: a Jastrow-type, or more generally a pair-product, ansatz is insufficient whenever the true ground state contains irreducible many-body correlations beyond the two-body level. For systems with three-body interactions, competing length scales, or strong collective organization, the pair-product assumption imposes a bias that no amount of optimization can overcome. Moving beyond this bias requires an ansatz that can, in principle, represent correlations of arbitrary many-body order while still respecting the bosonic exchange symmetry of the problem.

Both limitations point toward a more expressive and physically adaptable neural architecture. Kolmogorov--Arnold networks (KANs), introduced in Ref.~\cite{liu2025kankolmogorovarnoldnetworks} and grounded in the Kolmogorov--Arnold representation theorem~\cite{Kolmogorov1957,Arnold1957}, offer a natural candidate. In contrast to standard MLPs, where nonlinear activation functions are fixed on nodes and only the linear weights between them are learned, KANs place \emph{learnable} univariate functions on each edge of the network.
For polynomial or radial-basis-function edge parametrizations, the resulting maps are smooth and differentiable to any order, a property that is particularly important for NQS because the kinetic-energy contribution to the local energy requires first and second derivatives of the wave function. The learnable edge functions can adapt to both smooth collective structure at large scales and sharp short-range features near particle coincidences, potentially addressing both limitations identified above.

An additional practical advantage is interpretability: because each edge carries an explicit one-dimensional function, the internal structure of a trained KAN can be inspected directly---a capability that is absent in dense MLP-based NQS and that we exploit here to analyze the rank structure of the learned representations. 
KANs have recently been applied to quantum spin systems~\cite{Shamim2025}, nuclear few-body problems~\cite{Bedaque2025,Bedaque2025b}, and general quantum many-body Variational Monte Carlo calculations~\cite{Bedaque2025}, showing competitive or superior performance relative to MLP baselines; however, their application to continuous-space \emph{bosonic} systems with periodic boundary conditions, where permutation invariance, periodic embeddings, and cusp conditions must all be handled simultaneously, has not been explored.

In this paper, we fill this gap by constructing a KAN-enhanced Deep Sets neural quantum state for interacting bosons in periodic continuous space. Specifically, we combine the permutation-invariant Deep Sets architecture~\cite{Zaheer2017} with KAN layers and explicit pairwise features, and we incorporate an analytic cusp prefactor for singular interactions. 
The resulting ansatz is benchmarked and compared systematically against the Jastrow baseline across physically complementary Hamiltonians: Gaussian pair interactions in $d = 1, 2, 3$ spatial dimensions, the integrable one-dimensional Calogero--Sutherland model, and a genuine three-body Gaussian interaction. We additionally compare five KAN layer families within the same variational pipeline and analyze the internal rank structure of the trained representations. The paper is organized as follows. Section~\ref{sec:models} introduces the physical models. Section~\ref{sec:method} describes the KAN-enhanced Deep Sets ansatz, the treatment of cusp conditions, and the optimization and pretraining strategies. Section~\ref{sec:results} presents the numerical results, and Section~\ref{sec:discussion} discusses and summarizes their implications. Technical details on the construction and comparison of KAN layers are collected in Appendix~\ref{App:Kan layers}.

\section{Physical Models}\label{sec:models}
In this study, we focus on bosonic many-body systems in continuous  space with periodic boundary conditions. The dimensionality of the space depends on the specific model under study, but we generally assume that every direction is periodic with period $L$. The general form of the Hamiltonian is:
\begin{eqnarray}\label{eq:Hamiltonian}
    H = - \frac{1}{2}\sum_{i=1}^N \nabla_i^2 +\sum_{i<j}^N V(x_{i}, x_{j}) 
    + \!\!\sum_{i<j<k}^N\!\! V_{3}(x_{i}, x_{j}, x_{k}),
\end{eqnarray}
where $N$ is the total number  of particles, $V$ is the two-particle interaction potential, and the coordinates~$x_{i,j,k}$ are periodic, $x_{i} = x_{i} + L$. Our general setup is to fix the density, $\rho = N/L^{d}=\text{const}$, where $d$ is the dimensionality of the space; thus, $N$ and $L$ increase simultaneously to obtain results that can be relevant in the thermodynamic limit.

Note that we introduce the unity normalization of the kinetic term in the Hamiltonian~\eqref{eq:Hamiltonian}. Physically, this means that we set $\hbar^2/ma^2 = 1$, where $m$ is the particle mass and $a$ is some small characteristic length scale of the system, so that the kinetic coefficient equals $\tfrac{1}{2}$.
The Hamiltonian describes identical particles on the $d$-dimensional torus interacting with the two-body potential $V(x_{i}, x_{j})$ and the three-body potential $V_{3}(x_{i}, x_{j}, x_{k})$. In principle, our Hamiltonian could also have an external potential term $\sum_{i} U(x_{i})$, representing some external trap or periodic modulation that breaks translational symmetry. In this work, we describe systems with unbroken translational symmetry but briefly discuss the possible ansatz modification for the symmetry-broken case. 

Beyond their intrinsic theoretical interest, these models are directly connected to experiments with ultracold atoms, including those in the highly-excited Rydberg states, or with trapped-ion simulators \cite{Bloch2012,Browaeys2020, Blatt2012}, which offer high tunability of interaction ranges and densities.  From the perspective of Neural Quantum States (NQS), these systems provide clean, controllable benchmarks spanning smooth finite-range to singular long-range interactions, as well as potential multi-scale interactions, thereby probing both expressivity and inductive biases of learned wave functions. The goal of introducing potential three-body interactions was to further study how the model is capable of capturing three-body correlations. 

To diversify the range of different physical regimes, we used the following models: (i) short-range Gaussian repulsion model with only two-body interactions, (ii) long-range Calogero--Sutherland two-body interactions with singular core, and (iii) short-range Gaussian three-body interaction. We now discuss these potentials in more detail.

\subsection{Gaussian pairwise interaction}
\label{subsec:gauss}

The Gaussian potential can be viewed as a short-range potential, defined by the following expression:
\begin{equation}
    V(x_{i}, x_{j}) = \varepsilon e^{-||{\bf x}_{ij}||^2/\sigma^2},
\end{equation}
where the constant $\varepsilon$ is the amplitude, which is chosen to be positive (repulsive interactions); $\sigma$ controls the characteristic length scale of the interactions; 
$\|{\bf x}_{ij}\|$ is the distance between points ${\bf x}_i$ and ${\bf x}_j$ computed using the minimum-image convention~\cite{Allen1987,Frenkel2002}, i.e., among all periodic images of ${\bf x}_j$ the one closest to ${\bf x}_i$ is selected.
The default values of parameters are $\varepsilon = 2$ and $\sigma = 1$. 

The Gaussian potential is one of the simplest examples of a non-singular, short-range, purely repulsive interaction, and has already been used as a benchmark for NQS methods in continuous space~\cite{Carleo2017tVMC,pescia2022periodic}.
Because it is smooth and free of short-distance singularities, no cusp prefactor or other special treatment of short-range physics is required, making it an ideal clean reference case for assessing the
proposed ansatz in its simplest setting.
For small system sizes in one dimension (up to $N = 6$), the model is also amenable to numerically exact treatment via exact diagonalization (ED) in a plane-wave single-particle basis, which we use to validate the NQS results independently.

\subsection{Calogero--Sutherland model}
\label{subsec:CS}

The second benchmark is the one-dimensional Calogero--Sutherland (CS) model~\cite{Sutherland1971,Sutherland1971b}, which describes $N$ bosons on a ring of circumference $L$ interacting through the periodic inverse-square potential
\begin{equation}
  V(x_{i}, x_{j})= 
    \frac{g{\pi^2}/{L^2}}{\sin^2\!\bigl[\pi(x_i-x_j)/L\bigr]},
  \label{eq:HCS}
\end{equation}
with dimensionless coupling (we use $g=5$ below) and particle coordinates $x_i\in[0,L)$.
For this model, we adopt the convention $\hbar^2/2ma^2=1$ (equivalently, the kinetic operator is $-\nabla^2$ rather than $-\tfrac{1}{2}\nabla^2$), which is standard in the Calogero--Sutherland literature and consistent with the numerical results presented in Sec.~\ref{subsec:res_CS}.
The trigonometric denominator makes the long-range $1/r^2$ repulsion compatible with the ring geometry: for large $L$ the leading term recovers the flat-space inverse-square interaction, while the periodic images are automatically resummed.

Unlike the Gaussian model of Sec.~\ref{subsec:gauss}, the Calogero--Sutherland Hamiltonian is exactly integrable and admits a closed-form ground state.
The exact many-body wave function is a Bijl--Jastrow product of
sines~\cite{Sutherland1971,Sutherland1971b},
\begin{equation}
  \Psi_0(x_1,\ldots,x_N)
  \propto \prod_{i<j}
    \left|\sin\!\frac{\pi(x_i-x_j)}{L}\right|^{\lambda},
  \label{eq:CS_wf}
\end{equation}
where the exponent $\lambda = \tfrac{1}{2}(1+\sqrt{1+2g})$ is fixed by the coupling strength~$g$, and the corresponding ground-state energy is known analytically~\cite{Sutherland1971b}.
This integrable structure connects the model to random matrix theory, fractional exclusion statistics, and the Luttinger-liquid description of one-dimensional quantum liquids~\cite{Sutherland2004}.

From the perspective of NQS benchmarking, the CS model is a substantially more demanding test than the smooth Gaussian case.
Two features make it stringent.
First, the potential diverges as two particles approach each other, so the wave function must develop the non-analytic power-law behavior $\Psi\propto\prod_{i<j}|x_i-x_j|^\lambda$ at short distances.
A smooth neural network with analytic activation functions cannot reproduce this cusp automatically; without an explicit physics-informed prefactor, the local-energy variance diverges and optimization becomes unstable~\cite{Kato_cusp,Martyn_2023}.
We address this by incorporating the analytic cusp factor described in Sec.~\ref{subsec:cusp}.
Second, the interaction is genuinely long-ranged along the ring, so the ansatz must capture not only local short-distance avoidance but also the nonlocal algebraic correlations and the characteristic oscillatory structure of the pair-correlation function that extend across the entire system.
These two features together (singular short-distance physics and long-range periodic organization) make the CS model a reliable benchmark for testing whether the KAN-enhanced ansatz can handle singular continuum physics more robustly than a pair-product baseline.

\subsection{Three-body Gaussian-type interaction}
\label{subsec:3body}

To probe correlations that lie beyond the pair-product level, we consider a Hamiltonian~\eqref{eq:Hamiltonian} with a three-body interaction of Gaussian type,
\begin{equation}
  V_{3}(x_{i}, x_{j}, x_{k}) =  W
    \exp\!\left[-\left(
      \frac{x_{ij}^2+x_{jk}^2+x_{ki}^2}{R^2}
    \right)^{\!\alpha}\right],
  \label{eq:H3body}
\end{equation}
where $x_{ij}=\|{\bf x}_i-{\bf x}_j\|_{\mathrm{min}}$ denotes the minimum-image interparticle distance~\cite{Allen1987,Frenkel2002}, and the parameters $W=20$, $R=0.6$, $\alpha=2$ control the amplitude, spatial range, and sharpness of the interaction, respectively.

Three-body interactions of this type are not merely theoretical
constructs.
Effective three-body forces arise naturally in cold-atom platforms when virtual transitions of particles to higher lattice bands are integrated out~\cite{Johnson2009,Will2010}, and they can be engineered more
directly through lattice modulation, photon-assisted tunneling~\cite{Daley2014}, or programmable Rydberg-atom arrays~\cite{Browaeys2020,Samajdar2026}.
Their physical significance is broad: they can stabilize quantum phases that are inaccessible with purely pairwise Hamiltonians, modify few-body bound-state spectra in low-dimensional geometries, and alter the phase diagram qualitatively.
Here, the Gaussian envelope keeps the model smooth and free of ultraviolet singularities, so that the entire numerical challenge is representational rather than regularity-related.

From the perspective of NQS benchmarking, this Hamiltonian provides the most direct structural test of the proposed ansatz.
A Jastrow wave function is built from products of pair factors, $\log\Psi_J = \sum_{i<j}\phi(x_i-x_j)$, and has no natural mechanism for encoding irreducible three-body correlations: its pair-product structure imposes a bias that optimization alone cannot overcome.
Consequently, any reduction of the variational energy obtained by the KAN Deep Sets ansatz relative to the Jastrow baseline can be attributed directly to the network's ability to learn genuinely many-body information, not merely to having more trainable parameters.
This makes the three-body Gaussian model a definitive test of whether the proposed architecture moves beyond the pair-product approximation.

\section{KAN-Enhanced Neural Quantum State}
\label{sec:method}

We aim to determine the many-body ground states of the Hamiltonian~\eqref{eq:Hamiltonian}. For this purpose, we employ a Rayleigh--Ritz variational principle: 
\begin{equation}
    E[\Psi_\theta] = \langle\Psi_\theta|\hat H|
        \Psi_\theta\rangle / \langle\Psi_\theta|\Psi_\theta\rangle
        \geq E_0,
\end{equation}
where $|\Psi_\theta\rangle$ is a variational ansatz for the wave function, parametrized by some weights $\theta$, while $E_0$ is the exact ground-state energy of the many-body system under study. 

As for the variational ansatz, we employ neural quantum states. In particular, our ansatz is a combination of the previously-introduced Deep Sets architecture~\cite{Zaheer2017}, which enforces bosonic permutation symmetry, and KAN architecture for the parametrization of Deep Sets functions. This ansatz is then employed in the optimization of the energy expectation value by means of the Variational Monte Carlo (VMC) algorithm. Now, let us discuss both the ansatz and optimization in detail. 

\subsection{Variational ansatz: KAN Deep Sets}\label{subsec:ansatz}

Our wave function ansatz should be a continuous function of the $N$-particle coordinates with additional bosonic permutation symmetry and periodic boundary conditions. To enforce periodic boundary conditions, we apply periodic embeddings of the particle coordinates with sine and cosine functions. In particular, instead of coordinate~$x_{i}$, we use a pair $\{\sin{(2\pi x_{i}/L), \cos{(2\pi x_{i}/L)}}\}$, while the differences of particles coordinates along a certain axis are embedded as  pairs,
$$
    (x_{i} - x_{j})
    \to
    \bigl\{\sin{[2\pi (x_{i} - x_{j})/L], \cos{[2\pi (x_{i}-x_{j})/L]}}\bigr\}.
$$ 
This embedding effectively doubles the number of function arguments, but enforces periodicity from the start. 

To enforce bosonic permutation symmetry, we employ the Deep Sets ansatz as proposed in Ref.~\cite{Zaheer2017} and used in the context of neural quantum states in Ref.~\cite{pescia2022periodic}. 
The power of Deep Sets is based on the following theorem: 
\begin{thm}
    Let $F$ be a permutation-invariant function acting on a set of particle coordinates~$x_{i,l}$ ($i$ is the particle index and $l$ is the coordinate index in the $d$-dimensional space) taking values in $\mathbb{R}^{d}$ (or $\mathbb{T}^{d}$ for periodic boundary conditions).  
    Then, under suitable regularity assumptions, there exist functions $\phi$ and $\rho$, such that $F(x_{1,l}, x_{2,l}, \dots,x_{N,l}) = \rho\bigl(\sum_{i=1}^{N} \phi(x_{i,l})\bigr)$. 
\end{thm}
\noindent
Here $\phi$ is a vector function, acting from the particle space~$\mathbb{R}^{d}$ to some auxiliary feature space~$\mathbb{R}^{k}$, so this is effectively not a single but $k$ different functions, and $\rho$ acts from $\mathbb{R}^{k}$ to $\mathbb{R}$ (or $\mathbb{C}$). Since in the cases under study the Hamiltonians are real-valued, we hereafter restrict the function $\rho$ to act into $\mathbb{R}$.

Note that the Hamiltonians in this study are translationally invariant. To enforce this additional symmetry on the wave function, it is more convenient to work not with the coordinates $x_{i,l}$ themselves, but rather with pairwise coordinate differences $x_{i,l}-x_{j,l}$. 
There are $N(N-1)$ ordered pairs in total, and we can define our wave function ansatz as follows:
\begin{equation}
          \log\Psi_\theta(X) =
\rho_\KAN\!\left(\sum_{i\neq j}
              \phi_\KAN(x_{i,l}-x_{j,l})\right).
\end{equation}
The sum runs over all ordered pairs: the sine component of the embedding is odd under particle exchange, $\sin[2\pi(x_{i,l}-x_{j,l})/L] = -\sin[2\pi(x_{j,l}-x_{i,l})/L]$, so including both $(i,j)$ and $(j,i)$ makes the argument of $\rho_\KAN$, and hence $\Psi_\theta$, manifestly symmetric under any permutation of the particles.

We employ the Deep Sets ansatz to parametrize the wave function logarithm. Note that for bosonic systems, the ground state wave function does not change its sign and hence can be parametrized in this way. In the parametrization, we have introduced two different functions $\rho: \mathbb{R}^{k} \to \mathbb{R}$ and $\phi: \mathbb{R}^{2d} \to \mathbb{R}^{k}$, where the input dimension of $\phi$ is $2d$ due to argument doubling from the embedding in terms of both sines and cosines. The intermediate feature space dimension $k$ is one of the discrete parameters characterizing the expressivity of the ansatz and should be chosen depending on the problem at hand. The functions $\rho$ and $\phi$ are in turn represented as KAN neural networks. 

The KAN neural network is constructed from KAN layers $L$:~$\mathbb{R}^{m} \to \mathbb{R}^{n}$, acting sequentially on the inputs one after another: $\operatorname{KAN}(x) = L_{n}(L_{n-1}(\dots L_{2}(L_{1}(x))\dots))$. The single layer $L(x_{i})$:~$\mathbb{R}^{m} \to \mathbb{R}^{n}$ can be represented as $n \times m$ different functions: $y_{j} = \sum_{i=1}^{m} \varphi_{j,i}(x_{i})$, where $x_{i}$ are $m$ inputs and $y_{j}$ are $n$ outputs. $\varphi_{j, i}(x)$ are the single-variable functions, parametrized with some function ansatz. The precise form of this function ansatz determines the type of KAN layer. We describe the KAN layers employed in this study in Appendix~\ref{App:Kan layers}. 

Note that when the intermediate feature space dimension $k=1$ and $\rho$ is just an identity function $\rho(x)=x$, then the variational ansatz reduces to the Jastrow wave functions with $\phi(u) = \log f(u)$. Hence, the studied ans\"atze are a natural generalization of the Jastrow-type wave functions.

\subsection{Cusp treatment for singular interactions}
\label{subsec:cusp}

Among the relevant cases under study is the Calogero--Sutherland model, which has a singular potential at vanishing interparticle distances. This singular potential introduces cusp-like behavior into the ground state wave function,
$$
    \Psi \propto  |x_{i}-x_{j}|^\lambda ~~\mbox{ as }~~ |x_{i}-x_{j}|\to 0.
$$
Note that we employ the neural network to parametrize the wave function logarithm, and with this cusp behavior, the wave function logarithm becomes divergent. Any divergent behavior cannot be properly parametrized by the neural network, which approximates only regular functions. This may lead to training instabilities if the neural network ansatz is used naively with the singular potential. 

To mitigate the problem of cusp parametrization, it is possible to introduce a cusp-aware parametrization of the wave function: $\log\Psi_\theta(X) = \log J_\mathrm{cusp}(X) + f_\theta(X)$, where $J_\mathrm{cusp}(X)$ captures the correct singular behavior of the wave function logarithm and $f_\theta(X)$ is the residual parametrization as in the standard neural network with learnable weights. Note that $J_\mathrm{cusp}(X)$ must have correct singular behavior, but otherwise is rather arbitrary and has sufficient freedom in its definition. 

For general singular potentials, the wave function behavior at small particle distances should be determined from the analysis of the wave equation, but for the Calogero--Sutherland model, the exact ground state wave function and its asymptotics at small distances are known. 
In particular, the wave function behaves as $|x_{i}-x_{j}|^{\lambda}$ at small $|x_{i}-x_{j}|$ and as $(L - |x_{i} - x_{j}|)^{\lambda}$ at small $L - |x_{i} - x_{j}|$. Note that $x_{i} \in [0, L)$ and thus no other singularities are present. Therefore, we choose 
\begin{eqnarray}
   J_{\mathrm{cusp}}(X)
    &=& \prod_{i<j}
    \left\{
    \tanh\!\left(\pi \frac{|x_i-x_j|}{L}\right)\right.\notag
    \\
    &&\left.\times
    \tanh\!\left[\pi \left(1-\frac{|x_i-x_j|}{L}\right)\right]
    \right\}^{\lambda},\label{eq:cusp}
\end{eqnarray}
which has correct asymptotics.

\subsection{Optimization and training strategy}
\label{subsec:optim}

For the wave function optimization, we use the NetKet library~\cite{netket3:2022,netket2:2019}, which has all the necessary functions needed for NQS optimization. Let us briefly summarize the details of this optimization routine. 
We use  the energy expectation value as a loss function, which is computed by sampling the observable $E_\mathrm{loc}(x) = (H\Psi_\theta)(x)/\Psi_\theta(x)$, where the samples $x$ are drawn from $|\Psi_\theta(x)|^2$ with the help of the Metropolis--Hastings algorithm. 

We also compute the gradients with the help of sampling, where the relevant observable has the form $\nabla_\theta E = 2\big\langle (E_{\rm loc}-\langle E\rangle)\,\nabla_\theta \ln\Psi_\theta \big\rangle$, with the average again taken over samples drawn from $|\Psi_\theta(x)|^2$. 
The gradients are preconditioned with the stochastic reconfiguration (SR) method~\cite{Sorella1998, Sorella2007}: at each iteration the parameters are updated as $\theta \to \theta - \eta\,(S+\lambda\mathbb{I})^{-1}\nabla_\theta E$, where $S$ is the covariance matrix of $\nabla_\theta \ln\Psi_\theta$ estimated from the same samples and $\lambda$ is a diagonal shift that regularizes its inversion ($\lambda = 0.1$ unless stated otherwise). The learning rate $\eta$ is kept constant within each stage of the particle-number pretraining described below and is reduced geometrically from one stage to the next, $\eta_s = \eta_0/\gamma^{s}$, with $\eta_0 \in [0.01, 0.1]$ and $\gamma \in [1.08, 1.2]$ depending on the model. For the one-dimensional Gaussian model, $\eta_0 = 0.03$ and $\gamma = 1.08$, so that $\eta$ decreases from $0.03$ at $N=2$ to $0.016$ at $N=40$, with 200--500 SR iterations per stage. The energy and its gradient are estimated at every iteration from $N_{\rm samples} = 4096$ samples drawn from 32 independent Markov chains ($N_{\rm samples} = 6144$ with 64 chains in two and three dimensions; up to $\sim 3\times 10^{4}$ samples in the fine-tuning stages). 

For the Metropolis--Hastings sampling, we use Gaussian proposals that displace all particle coordinates simultaneously with a fixed width $\sigma$ ($\sigma = 0.35$ in units of the mean interparticle distance for the one-dimensional Gaussian model). Consecutive samples of a chain are separated by $\max(50, 2Nd)$ proposals, and the first 100 samples of every chain are discarded at each iteration to ensure thermalization. At fixed $\sigma$ the acceptance ratio decreases with $N$, from $\approx 0.77$ at $N=5$ to $\approx 0.33$ at $N=40$ for the one-dimensional Gaussian model.

During the training, we use particle-number-based wave function pretraining --- we start NQS optimization with a small number of particles $N=\{2,...,5\}$ and then, after convergence, we employ the obtained NQS to initialize the wave function for a larger number of particles. This is always possible for the Deep Sets-based NQS ans\"atze, since the function $\phi$ in the Deep Sets definition depends on the coordinate difference of only one pair of particles and is identical for all pairs. Hence, the dependence on the number of particles only arises in the sum over pairs $\sum_{i\neq j} \phi(x_{i}-x_{j})$ in the argument of $\rho$. To increase the number of particles, we do not change the functions $\rho$ and $\phi$, but just extend the range of the sum. At the same time, we also increase the system size $L$ in the embeddings and in the corresponding Hamiltonian, so that the density remains constant. In most cases under study, this wave function initialization appears already close to the true ground state and allows for a smooth increase of the particle number at a fixed density. 

In some cases, we also use the wave function optimized at particular values of the Hamiltonian parameters as the initialization for other (but close) values of the Hamiltonian parameters and fixed $N$.

\section{Results}
\label{sec:results}

\subsection{Gaussian interaction: validation and scaling}
\label{subsec:res_gauss}
\begin{figure}[t]
  \includegraphics[width=\columnwidth]{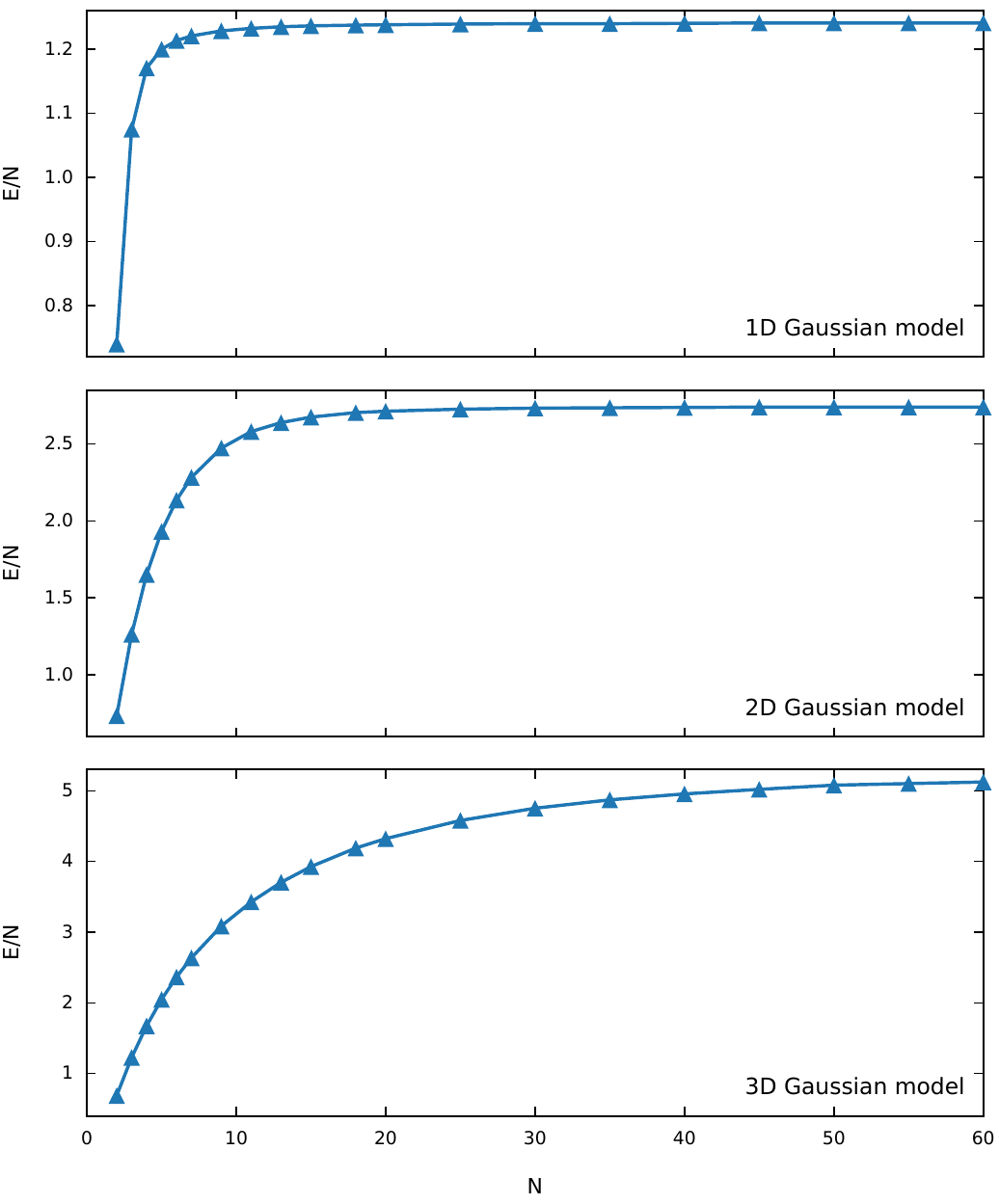}
  \caption{Ground-state energy per particle $E/N$ as a function of particle number $N$ for the one-dimensional (top), two-dimensional (middle), and three-dimensional (bottom) Gaussian model ($\varepsilon = 2$, $\sigma = 1$, unit density $\rho = 1$). All results are obtained with the SplineKAN--NQS ansatz using iterative particle-growth pretraining; the model has 2884, 4776, and 10010 trainable parameters in one, two, and three dimensions, respectively, reflecting the larger layer widths needed to maintain accuracy as the input dimensionality grows. In each panel the energy increases smoothly with $N$, consistent with the expected approach to the thermodynamic limit.}
  \label{fig:gauss_scaling}
\end{figure}

\begin{figure}[t]
  \includegraphics[width=0.9\columnwidth]{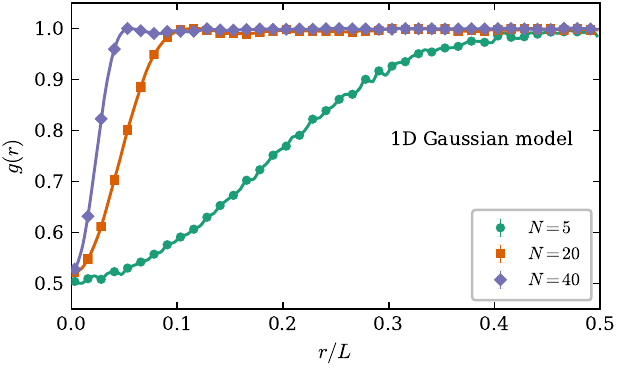}\\
  \includegraphics[width=0.9\columnwidth]{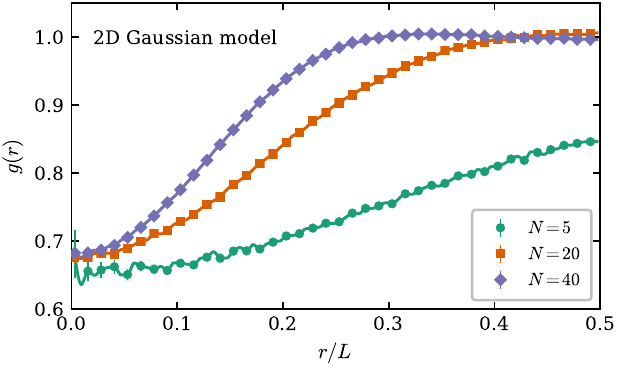}
  \caption{Pair-correlation function $g(r)$ as a function of the rescaled pair distance $r/L$ for the one-dimensional (top panel) and two-dimensional (bottom panel) Gaussian model ($\varepsilon = 2$, $\sigma = 1$, unit density $\rho = 1$), computed using the compact (tiny) KAN--NQS model, shown for several particle numbers $N$. In both cases $g(r)$ exhibits a clear short-range repulsion hole at $r \lesssim \sigma$, rising smoothly toward the uncorrelated limit $g(r) \to 1$ at large separations. The profiles converge systematically with increasing $N$, consistent with the approach to the thermodynamic limit at fixed density. The horizontal axis is normalized by the box length $L$, so that results at different $N$ are directly comparable; the maximum accessible separation is $r/L = 1/2$ by the minimum-image convention.}
  \label{fig:gauss_gr}
\end{figure}

We begin by validating the KAN--NQS ansatz against numerically exact results for small particle numbers in one spatial dimension. Unless stated otherwise, all results use SplineKAN layers. The energy-scaling results (Fig.~\ref{fig:gauss_scaling}) use a larger model whose width was increased with spatial dimension to maintain accuracy (2884 parameters in $d=1$, 4776 in $d=2$, 10010 in $d=3$); the pair-correlation functions (Fig.~\ref{fig:gauss_gr}) and the ED validation below use the compact tiny model (368 parameters in $d=1$, 464 in $d=2$).

Our exact diagonalization (ED) implementation works entirely in momentum space: the single-particle states are plane waves with integer momentum indices $k \in [-N_\mathrm{mode}, N_\mathrm{mode}]$, and the many-body basis is the bosonic occupation-number (Fock) space over the resulting $M = 2N_\mathrm{mode}+1$ modes. 
The kinetic energy is diagonal in this basis, with single-particle dispersion $T_k = \tfrac{1}{2}(2\pi k/L)^2$,
while the Gaussian interaction contributes off-diagonal matrix elements whose Fourier coefficients are
\begin{equation}
  \tilde{V}(q) = \frac{\varepsilon}{L}\int_{-L/2}^{L/2}
    e^{-x^2/\sigma^2}\cos\!\left(\frac{2\pi q x}{L}\right)dx,
  \label{eq:Vq}
\end{equation}
computed from the minimum-image potential directly; in the limit $L\gg\sigma$ this reduces to the closed-form approximation $\varepsilon\sigma\sqrt{\pi}/L\cdot\exp[-(\pi\sigma q/L)^2]$ used in Ref.~\cite{pescia2022periodic}.
The resulting sparse Hamiltonian matrix is diagonalized using a Lanczos iterative routine to extract only the lowest eigenpair, keeping the computational cost manageable for small $N$. The principal approximation parameter is the momentum cutoff $N_\mathrm{mode}$; we verify basis-size convergence by checking that the energy changes by less than $10^{-5}$ per particle upon increasing $N_\mathrm{mode}$.

Table~\ref{tab:ED} compares the ED energies with the corresponding KAN--NQS results for $N=2$, $3$, and $5$ bosons at unit density in one dimension.
We observe that the NQS energies agree with ED to within $\Delta E/N \lesssim 2\times10^{-4}$ across all system sizes studied.
The local-energy variances per particle remain small throughout ($\mathrm{Var} < 2\times 10^{-3}$), confirming that the optimized wave function is close to a true stationary state of the Hamiltonian and that the Monte Carlo estimator is well-controlled. This agreement validates the ansatz and the training pipeline in the regime where an independent quasi-exact benchmark is available, before proceeding to larger particle numbers where ED becomes intractable.
\begin{table}[h]
\begin{ruledtabular}
\begin{tabular}{cccc}
$N$ & $E_\mathrm{ED}/N$ & $E_\mathrm{NQS}/N$ & $\mathrm{Var}/N$ \\
\hline
2 & 0.73875618 & 0.73876371 & $1.17\times10^{-3}$ \\
3 & 1.07403318 & 1.07404973 & $1.32\times10^{-3}$ \\
5 & 1.19903844 & 1.19917370 & $1.81\times10^{-3}$ \\
\end{tabular}
\end{ruledtabular}
\caption{Finite-basis exact-diagonalization benchmark for the one-dimensional Gaussian model ($\varepsilon=2$, $\sigma=1$, unit density) compared with the corresponding KAN--NQS results. All energies are reported per particle; $\mathrm{Var}/N$ denotes the variance of the total local energy, $\langle E_\mathrm{loc}^2\rangle - \langle E_\mathrm{loc}\rangle^2$, divided by $N$ and averaged over the last 50 optimization steps, as in Tables~\ref{tab:gauss2d} and~\ref{tab:3body}.
}\label{tab:ED}
\end{table}

Having validated the ansatz against ED for small $N$, we now turn to larger system sizes where ED becomes intractable. Figure~\ref{fig:gauss_scaling} shows the variational energy per particle $E/N$ as a function of $N$ for the Gaussian model at unit density in one, two, and three spatial dimensions, obtained with the KAN--NQS ansatz using the iterative particle-growth pretraining strategy described in Sec.~\ref{subsec:optim}. In all three cases the energy per particle increases smoothly and monotonically with $N$, consistent with the expected approach toward the thermodynamic limit from below as the finite-size corrections to the bulk energy density diminish. The curves show no signs of optimization instability or non-monotonic jumps, confirming that the particle-growth pretraining reliably transfers the learned wave-function structure from smaller to larger systems without loss of accuracy.
The energy variance remains sufficiently small in all cases to ensure reliable energy estimates, with statistical uncertainties below $0.1\%$ of the reported energies throughout.

Beyond energetics, the pair-correlation function $g(r)$ provides a direct window into the spatial microstructure of the many-body state and is the observable most directly comparable to time-of-flight and noise-correlation measurements in cold-atom experiments~\cite{Altman2004,Folling2005}. We evaluate $g(r)$ as the radial distribution function from histograms of minimum-image pair distances accumulated over Monte Carlo samples,
\begin{equation}
  g(r_k) = \frac{L^d\,\mathrm{hist}(r_k)}{M\,N^2\,J(r_k)\,\delta r},
  \label{eq:gr}
\end{equation}
where $r_k$ is the centre of the $k$-th histogram bin, $M$ is the number of Monte Carlo samples, $\delta r = L/(2\,N_\mathrm{bins})$ is the bin width, and $J(r)$ is the surface-element factor
\begin{equation}
  J(r) = \begin{cases}
    1,       & d = 1, \\
    2\pi r,  & d = 2, \\
    4\pi r^2,& d = 3.
  \end{cases}
  \label{eq:Jacobian}
\end{equation}
This normalization ensures that $g(r) \to 1$ at large separations, corresponding to the uncorrelated uniform-density reference.

Figure~\ref{fig:gauss_gr} shows $g(r)$ for several particle numbers in one and two spatial dimensions. In both cases the correlation function develops a clear depletion at short distances (a repulsion hole) whose depth and width reflect the finite-range Gaussian repulsion: particles are unlikely to be found within a distance $r \lesssim \sigma$ of one another, and $g(r)$ rises steeply toward unity as the separation increases beyond the interaction range. The profiles are smooth and free of artefacts throughout the accessible range $r \in [0, L/2]$, confirming that the sampling is well converged and that the variational wave function correctly captures the short-range structure imposed by the interaction.

The system-size dependence of $g(r)$ is mild and systematic: as $N$ increases at fixed unit density, the profiles converge toward a limiting curve, consistent with the expected approach to the thermodynamic limit. The convergence is already visible for moderate particle numbers, suggesting that the bulk pair-correlation structure is well represented even at the system sizes studied here. In two dimensions, the approach to $g(r) = 1$ at large $r$ is somewhat slower than in one dimension, reflecting the larger number of interacting neighbors at fixed density in higher spatial dimensions. Taken together, these results demonstrate that the KAN--NQS ansatz accurately captures not only the ground-state energy but also the spatial microstructure of the interacting Bose gas across spatial dimensionalities, providing a basis for direct comparison with experimentally accessible observables.

\subsection{Calogero--Sutherland model}
\label{subsec:res_CS}

The Calogero--Sutherland model provides a stringent test of the ansatz because an exact analytical benchmark is available for all $N$~\cite{Sutherland1971,Sutherland1971b}: the ground-state energy of the periodic Hamiltonian with the interaction~\eqref{eq:HCS} is known in closed form,
\begin{eqnarray}
    E_0(N) = \frac{\pi^2}{N^2}\,\lambda^2\,\frac{N(N^2-1)}{3}
\end{eqnarray}
with $\lambda = \tfrac{1}{2}(1+\sqrt{11}) \approx 2.1583$ (for $g=5$).
This allows us to assess the absolute accuracy of the variational result rather than only its convergence with respect to a reference method.

\begin{figure}[t]
  \includegraphics[width=\columnwidth]{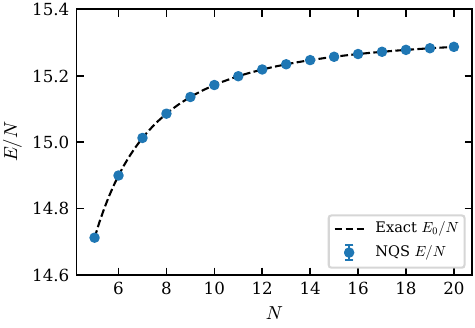}
  \caption{Variational energy per particle $E/N$ of the KAN--NQS ansatz (circles) compared with the exact ground-state energy $E_0/N$ (dashed line) for the one-dimensional Calogero--Sutherland model at coupling $g = 5$ and unit density, for systems of up to $N = 20$ particles. Error bars (smaller than the symbols) denote the standard error of the mean over the last 50 optimization steps. The relative error $|E - E_0|/E_0$ is below $2\times10^{-5}$ for all system sizes shown and of order $10^{-6}$ for most of them. Results use a ModifiedChebyKAN model with $\phi\colon[2,10]$, $\rho\colon[10,1]$ plus the analytic cusp prefactor~\eqref{eq:cusp} (161 trainable parameters).}
  \label{fig:CS_energy}
\end{figure}

Figure~\ref{fig:CS_energy} shows the variational energy per particle $E/N$ as a function of $N$ for systems of up to $N = 20$ bosons on a ring at unit density. It increases monotonically with $N$, as expected for a system with long-range repulsion approaching the thermodynamic limit, and the variational ansatz tracks this trend smoothly throughout. The relative error is below $2\times10^{-5}$ for all system sizes and typically of order $10^{-6}$, demonstrating that the cusp-aware KAN--NQS ansatz achieves near-exact accuracy for this demanding benchmark. 

The characteristic optimization dynamics of the CS model differ qualitatively from the smooth Gaussian case. Because the cusp prefactor $J_\mathrm{cusp}$ defined in Eq.~\eqref{eq:cusp} encodes the dominant singular short-distance structure from the outset, the variational energy reaches the correct order of magnitude very early in training and subsequently changes only modestly. The variance, by contrast, continues to decrease over a much longer optimization window as the network progressively improves the description of the longer-range many-body correlations along the ring. This separation of timescales --- fast energy convergence followed by slow variance reduction --- is a direct consequence of the cusp decomposition: the non-analytic short-range physics is handled analytically, leaving the network to learn only the smooth remainder, which is a substantially easier optimization target. The fact that the energy stabilizes before the variance becomes small is also consistent with a non-convex loss landscape in which many parameter configurations reproduce the correct singular structure while differing in their description of the collective long-range order. Without the cusp prefactor, by contrast, the local-energy variance develops large spikes whenever two particles approach each other, destabilizing the stochastic gradient estimates and preventing reliable convergence, in line with observations reported for other continuous-space NQS applied to singular potentials~\cite{Kato_cusp, Martyn_2023, pescia2022periodic}.

In addition to the variational energy, the pair-correlation function $g(r)$ provides a sensitive probe of whether the learned wave function captures the correct spatial organization of the bosonic fluid, going beyond the energy alone. For the Calogero--Sutherland model this observable is particularly informative: the inverse-square repulsion imposes a strong correlation hole at short distances and generates pronounced oscillations at larger separations that reflect the quasi-crystalline long-range order characteristic of this integrable system.

\begin{figure}[t]
  \includegraphics[width=\columnwidth]{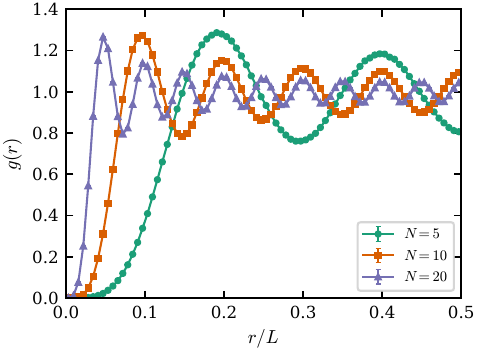}
  \caption{Pair-correlation function $g(r)$ as a function of the rescaled pair distance $r/L \in [0, 1/2]$ for the one-dimensional Calogero--Sutherland model at coupling $g = 5$ ($\lambda \approx 2.1583$) and unit density, computed from the optimized KAN--NQS wave function for $N = 5$ (green), $10$ (orange), and $20$ (purple) particles. Error bars (smaller than the symbols) indicate one standard error estimated from five independent Monte Carlo sampling runs of the optimized wave function. All profiles show a strong suppression at short distances consistent with the power-law cusp $g(r) \sim r^{2\lambda}$ imposed by the inverse-square repulsion, followed by pronounced oscillations whose period decreases with increasing $N$ as the effective interparticle spacing $L/N$ shrinks.}
  \label{fig:CS_gr}
\end{figure}

Figure~\ref{fig:CS_gr} shows $g(r)$ evaluated from the optimized KAN--NQS wave function for $N = 5$, $10$, and $20$ particles. In all cases the correlation function is strongly suppressed at short distances, rising steeply from zero near $r = 0$ in a manner consistent with the power-law cusp $\Psi \propto \prod_{i<j}|x_i - x_j|^\lambda$ built into the ansatz via the prefactor $J_\mathrm{cusp}$: had the cusp been absent, $g(r)$ would remain artificially finite at coalescence, signaling a failure to reproduce the correct short-range physics. Beyond the repulsion hole, the profiles develop clear oscillations whose period shrinks as $N$ increases, reflecting the tightening of the effective lattice spacing $L/N$ as more particles are added at fixed density. These oscillations are a hallmark of the strong long-range repulsion in the CS model, which organizes particles into a quasi-periodic arrangement along the ring even in the absence of an external lattice potential.

The systematic evolution of $g(r)$ with $N$ confirms that the KAN--NQS ansatz is learning genuine many-body structure rather than a few-body artifact: the correlation profiles change consistently and predictably as the system size grows, converging toward the expected thermodynamic-limit behavior. Taken together with the near-exact energies reported above, these results establish that the cusp-aware KAN--NQS ansatz successfully reproduces both the global energetics and the local spatial structure of the Calogero--Sutherland ground state across the range of system sizes studied.

\subsection{Beyond pairwise correlations: comparison with the
            Jastrow baseline}
\label{subsec:res_jastrow}
The benchmarks presented in Secs.~\ref{subsec:res_gauss} and~\ref{subsec:res_CS} demonstrate that the KAN--NQS ansatz achieves accurate ground-state energies and pair-correlation functions across a range of smooth and singular interactions. 
We now turn to the question of whether the additional expressive power of the KAN Deep Sets architecture produces a measurable physical advantage over simpler variational forms, specifically in regimes where the pair-product approximation is expected to become insufficient.

As the reference baseline, we use a Jastrow-type ansatz,
\begin{equation}
  \log\Psi_J(X) = \sum_{i \neq j} \phi(x_i - x_j),
  \label{eq:Jastrow}
\end{equation}
where $\phi$ is a learnable pair function; for the two-dimensional Gaussian benchmark (Sec.~\ref{subsubsec:gauss2d}) it is parametrized by a small PRKAN network (910~parameters), and for the three-body benchmark (Sec.~\ref{subsubsec:3body}) by a multilayer perceptron (4064~parameters, matched to the KAN--NQS parameter count).
The Jastrow form~\eqref{eq:Jastrow} is the standard pair-product variational ansatz in continuous-space boson physics~\cite{jastrowmany,mcmillan,Ceperley} and is physically transparent: it encodes correlations directly through optimized pair factors, naturally incorporates two-body cusp conditions, and yields the exact ground state of the Calogero--Sutherland model~\cite{Sutherland1971}. 
At the same time, its fundamental limitation is equally explicit: because all correlations enter only through a product of pair factors, genuinely collective or irreducible many-body structure cannot be represented directly, regardless of how flexibly the pair function $\phi$ is parametrized. 
All comparisons reported below are performed at comparable numbers of parameters, so that any observed difference in variational energy reflects a genuine difference in the expressivity of the two ans\"atze rather than a difference in the number of trainable parameters.

The central question we address is the following: in which physical regimes does the richer many-body structure of the KAN Deep Sets ansatz produce a measurable variational improvement over the pair-product baseline?
Based on the structure of the Hamiltonians introduced in Sec.~\ref{sec:models}, we expect the answer to depend on the character of the dominant correlations.
For smooth, moderate-coupling, purely pairwise interactions the Jastrow form should be nearly sufficient, and the KAN--NQS improvement, if any, should be modest.
For interactions that generate correlations beyond the two-body level, e.g., explicitly, as in the three-body Hamiltonian of Sec.~\ref{subsec:3body}, the pair-product bias should become a serious limitation, and the more expressive ansatz should show a clear advantage.
The comparisons below are designed to test this picture systematically, spanning a Gaussian interaction at large coupling in two dimensions and an explicitly three-body potential.

\subsubsection{2D Gaussian interaction at large coupling}
\label{subsubsec:gauss2d}

We first consider the Gaussian model in two spatial dimensions at large interaction strength $\varepsilon = 30$ and density $\rho = 1.2$, a regime where strong repulsion significantly modifies the collective structure of the bosonic fluid relative to the moderate-coupling case studied in Sec.~\ref{subsec:res_gauss}.
Even though the Hamiltonian remains purely pairwise and smooth, the large coupling amplifies the role of many-body correlations in the optimized wave function, making this a natural first test of whether the KAN Deep Sets ansatz improves upon the pair-product description.

\begin{figure}[t]
  \includegraphics[width=\columnwidth]{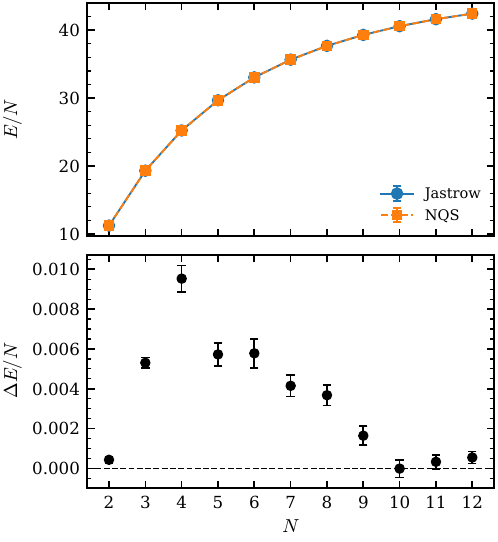}
  \caption{Comparison of the Jastrow baseline and the KAN--NQS ansatz for the two-dimensional Gaussian model at large coupling $\varepsilon = 30$ and density $\rho = 1.2$. \textit{Top panel}: energy per particle $E/N$ as a function of particle number $N$ for the Jastrow ansatz (blue circles) and the KAN--NQS ansatz (orange squares). The two curves are nearly indistinguishable on this scale, reflecting the dominance of pairwise correlations for a smooth finite-range interaction. \textit{Bottom panel}: energy difference per particle $\Delta E/N = (E_J - E_\mathrm{NQS})/N$ as a function of $N$. 
  Positive values indicate that the KAN--NQS ansatz achieves a lower variational energy than the Jastrow baseline. Error bars represent one standard error estimated from the last 50 optimization iterations. 
  }\label{fig:gauss2d_jastrow}
\end{figure}

Figure~\ref{fig:gauss2d_jastrow} shows the energy per particle $E/N$ and the energy difference per particle $\Delta E/N = (E_J - E_\mathrm{NQS})/N$ between the Jastrow baseline and the KAN--NQS ansatz as functions of $N$ for $N = 2$ to $12$.
The KAN--NQS ansatz achieves a statistically significant lower variational energy than the Jastrow baseline for moderate $N = 3$--$9$, while for $N \geq 10$ the difference becomes less statistically resolved.
The decrease of $\Delta E/N$ with $N$ is consistent with the expectation that pairwise structure dominates increasingly in the thermodynamic limit for a smooth, finite-range interaction.
\begin{table}[h]
\begin{ruledtabular}
\begin{tabular}{ccccccc}
$N$ & $E_J/N$ & $E_\mathrm{NQS}/N$ & $\mathrm{Var}_J/N$ &
$\mathrm{Var}_\mathrm{NQS}/N$ & $\sigma_J/N$ &
$\sigma_\mathrm{NQS}/N$ \\
\hline
4  & 25.2398 & 25.2303 & 1.0844 & 1.2568 & $0.00041$ & $0.00052$ \\
8  & 37.6901 & 37.6864 & 2.0848 & 2.1370 & $0.00037$ & $0.00037$ \\
12 & 42.4374 & 42.4369 & 0.9588 & 0.9420 & $0.00023$ & $0.00020$ \\
\end{tabular}
\end{ruledtabular}
\caption{Quantitative comparison for the two-dimensional Gaussian benchmark at large coupling $\varepsilon = 30$ and density $\rho = 1.2$. Statistical uncertainties $\sigma/N$ are the standard error of the mean over the last 50 iterations. 
The Jastrow ansatz has 910 trainable parameters and the KAN--NQS ansatz has 1212; both use PRKAN layers for the pair function. All energies, variances, and statistical uncertainties are reported per particle.}\label{tab:gauss2d}
\end{table}

Importantly, the improvement visible in Fig.~\ref{fig:gauss2d_jastrow} for moderate $N$ is not merely an isolated numerical fluctuation; it is consistent across this range and is also reflected in the optimization trajectory, where the KAN--NQS ansatz consistently explores a lower-energy region of parameter space than the Jastrow baseline under identical training conditions.
This indicates a genuine difference in the expressivity of the two variational families rather than an artifact of the specific optimization run. The variance, by contrast, does not show a systematic trend between the two ans\"atze (Table~\ref{tab:gauss2d}): it is slightly higher for the NQS at $N = 4$ and $N = 8$, and slightly lower at $N = 12$. This makes the two-dimensional Gaussian benchmark qualitatively different from the three-body case discussed in Sec.~\ref{subsubsec:3body}, where the variance reduction is the most compelling signal of improved physical fidelity. Here, the primary evidence for the advantage of the KAN Deep Sets ansatz is the consistent energy improvement, while the variance signal remains inconclusive.

\subsubsection{Three-body Gaussian interaction}
\label{subsubsec:3body}

The three-body benchmark provides the most direct structural test of whether the KAN Deep Sets ansatz genuinely goes beyond the pair-product level.
Unlike the two-dimensional Gaussian case of Sec.~\ref{subsubsec:gauss2d}, where the Hamiltonian is pairwise and any beyond-Jastrow improvement reflects only the effective many-body character of the optimized wave function, here the interaction itself is irreducibly three-body: no decomposition into a sum of pair factors can reproduce the potential energy in Eq.~\eqref{eq:H3body}.
The Jastrow ansatz therefore faces a fundamental representational limitation that is independent of how flexibly the pair function $\phi$ is parametrized, and any energy improvement achieved by the KAN--NQS ansatz can be attributed directly to the network learning genuinely many-body information.

\begin{figure}[t]
  \includegraphics[width=\columnwidth]{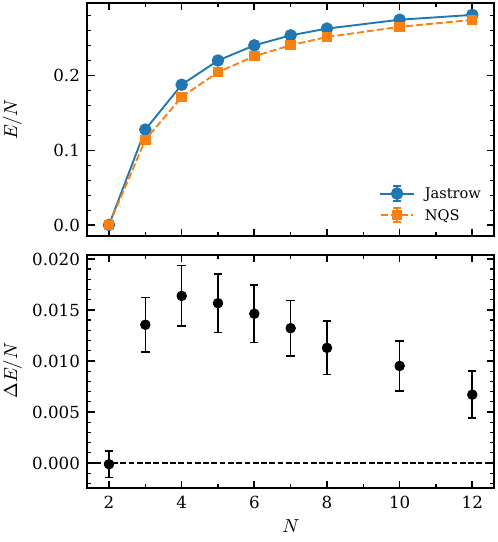}
  \caption{Comparison of the Jastrow baseline and the KAN--NQS  ansatz for the two-dimensional three-body Gaussian interaction  with parameters $W = 20$, $R = 0.6$, $\alpha = 2$, at unit  density.
  \textit{Top panel}: energy per particle $E/N$ as a function of  particle number $N$ for the Jastrow ansatz (blue circles) and
  the KAN--NQS ansatz (orange squares).
  The KAN--NQS ansatz achieves a systematically lower energy at all $N$, with the separation between the two curves remaining
  visible on the scale of the plot.
  \textit{Bottom panel}: energy difference per particle   $\Delta E/N = (E_J - E_\mathrm{NQS})/N$ as a function of $N$.
  Positive values confirm that the KAN--NQS ansatz outperforms the Jastrow baseline throughout.
  All values are obtained by re-evaluating the optimized wave functions at fixed parameters with 32 independent Monte Carlo measurements of 8192 samples each.
  Error bars show the Monte Carlo statistical error $\sigma$ of a single measurement, averaged over the 32 measurements; in the bottom panel the errors of the two ans\"atze are combined in quadrature.
  }\label{fig:3body_jastrow}
\end{figure}
Figure~\ref{fig:3body_jastrow} shows the energy per particle $E/N$ and the energy difference per particle $\Delta E/N = (E_J - E_\mathrm{NQS})/N$ as functions of $N$ for both ans\"atze.
The KAN--NQS ansatz achieves a systematically lower variational energy than the Jastrow baseline across all system sizes studied, with the energy difference remaining positive and statistically significant throughout.
The quantitative results are summarized in Table~\ref{tab:3body}: $\Delta E/N$ decreases with $N$, but remains nonzero and well above the statistical uncertainties at every system size.
The decreasing trend with $N$ is consistent with the short-range nature of the three-body Gaussian interaction: as the system grows at fixed density, the fraction of particle triples that are simultaneously close enough to interact diminishes, reducing the relative weight of the irreducible three-body correlations in the ground state.

\begin{table}[h]
\begin{ruledtabular}
\begin{tabular}{ccccccc}
$N$ & $E_J/N$ & $E_\mathrm{NQS}/N$ & $\mathrm{Var}_J/N$ &
$\mathrm{Var}_\mathrm{NQS}/N$ & $\sigma_J/N$ &
$\sigma_\mathrm{NQS}/N$ \\
\hline
4  & 0.18776 & 0.17139 & 0.9053 & 0.2561 & 0.00264 & 0.00138
   \\
8  & 0.26286 & 0.25158 & 1.1531 & 0.6757 & 0.00208 & 0.00158
   \\
12 & 0.28120 & 0.27450 & 1.1983 & 0.9154 & 0.00173 & 0.00153
   \\
\end{tabular}
\end{ruledtabular}
\caption{Quantitative comparison for the three-body Gaussian benchmark in two dimensions. Energies and variances are averages over 32 independent Monte Carlo measurements (8192 samples each) of the optimized wave functions at fixed parameters; $\sigma/N$ is the Monte Carlo statistical error of a single measurement, averaged over the 32 measurements. Both ans\"atze have 4064 trainable parameters. All energies, variances, and statistical uncertainties are reported per particle.}\label{tab:3body}
\end{table}
The most compelling evidence for the physical significance of the KAN--NQS advantage, however, comes not from the energy difference alone but from the variance reduction.
As shown in Table~\ref{tab:3body}, the local-energy variance per particle is substantially lower for the KAN--NQS ansatz than for the Jastrow baseline across all system sizes: at $N = 4$ the ratio $\mathrm{Var}_J / \mathrm{Var}_\mathrm{NQS}$ exceeds three, and even at $N = 12$ it remains approximately $1.3$.
This persistent suppression of the variance is a strong diagnostic that goes beyond the energy comparison: by the zero-variance principle~\cite{Ceperley}, the variance vanishes if and only if the trial wave function is an exact eigenstate of the Hamiltonian, thus a lower variance indicates not merely a lower upper bound on the ground-state energy but a more faithful representation of the true many-body state.
The fact that the KAN--NQS ansatz achieves both lower energy and lower variance simultaneously rules out the possibility that the energy improvement is a statistical fluctuation or an artifact of the optimization, and instead indicates that the architecture is encoding physical information about the three-body correlations that the pair-product form cannot represent.

This interpretation is further supported by the structure of the two ans\"atze: the KAN Deep Sets wave function aggregates learned features over the full $N$-particle configuration before the readout, allowing it in principle to encode correlations of arbitrary many-body order, whereas the Jastrow form is constrained by construction to the pair-product subspace.
The advantage of the former is therefore tied to the structure of the interaction itself, not simply to the presence of more trainable parameters, as confirmed by the matched-parameter-budget comparisons reported in Table~\ref{tab:3body}.

\section{Conclusions}\label{sec:discussion}

We have introduced a permutation-invariant, Kolmogorov--Arnold-enhanced Deep Sets neural quantum state for interacting bosons in continuous space with periodic boundary conditions. The ansatz combines learnable univariate edge functions with explicit pairwise coordinate-difference inputs, periodic sine--cosine embeddings, and, for singular interactions, an analytic cusp prefactor that encodes the correct short-distance behavior of the wave function. 
We have shown that this construction is both numerically stable to optimize and competitive across a broad and physically complementary set of benchmarks, spanning smooth finite-range interactions, an exactly solvable singular long-range model, and a genuinely irreducible three-body interaction.

The physical picture that emerges is one of increasing advantage for the KAN Deep Sets ansatz as the correlations present in the ground state move beyond the pair-product level. 
For smooth, moderate-coupling Gaussian interactions in $d=1,2,3$ dimensions, the ansatz reproduces quasi-exact exact-diagonalization energies for small $N$, scales smoothly to larger particle numbers under the particle-growth pretraining strategy, and accurately captures the
short-range repulsion hole and its systematic evolution with $N$ in the pair-correlation function $g(r)$. 
For the integrable Calogero--Sutherland model, the cusp-aware ansatz achieves near-exact energies and faithfully reproduces the long-range oscillatory structure of $g(r)$, confirming that the analytic cusp decomposition successfully separates the non-analytic short-distance physics from the smooth long-range correlations that the network must learn. 
Finally, for interactions that generate correlations beyond the two-body level -- most directly the three-body Gaussian potential, but also the large-coupling two-body Gaussian case -- the KAN Deep Sets ansatz yields systematically lower variational energies than a parameter-matched Jastrow baseline. 
The simultaneous reduction of both energy and variance in this regime rules out a statistical or optimization artifact and instead indicates that the architecture is encoding genuine many-body information that the pair-product form cannot represent by construction.

Among the five KAN layer families compared within the same variational pipeline, the parameter-reduced radial-basis construction (PRKAN) provided the best overall balance of expressivity, optimization stability, and parameter efficiency, and is recommended as the default choice for continuous-space bosonic problems of the type studied here. 
By contrast, jointly optimizing amplitude, frequency, and phase parameters in a harmonic (sine) layer proved comparatively ill-conditioned. 

The main limitation of the present approach is that the pairwise embedding scales as $O(N^2)$ in both memory and forward-pass cost, which will become the computational bottleneck for large particle numbers; the low-rank structure identified in our singular-value analysis suggests that this cost can likely be mitigated through low-rank compression or message-passing/equivariant graph-network architectures that preserve permutation symmetry at reduced cost. 
A second limitation is that the present ansatz is restricted to real-valued wave functions, which is natural for bosonic ground states but precludes a direct extension to systems with gauge fields, synthetic magnetic flux, or fermionic exchange statistics.

Looking forward, natural extensions of this work include: (i) scaling to larger systems and higher dimensions using the low-rank compression strategies motivated by the singular-value analysis; (ii) extending the construction to fermionic systems via antisymmetrized Deep Sets architectures built on the present bosonic framework; (iii) incorporating complex-valued phases to treat systems with gauge fields or synthetic magnetic flux; (iv) extending the approach to excited states and to finite-temperature or non-equilibrium properties via purification or time-dependent variational Monte Carlo; and (v) direct quantitative comparison with experimentally measured pair-correlation functions in ultracold Bose gases. 
Taken together, our results establish KAN-enhanced Deep Sets neural quantum states as an accurate, interpretable, and physically motivated variational ansatz for continuous-space bosonic matter, with a clear and quantifiable advantage in precisely the regimes -- singular interactions and irreducible many-body correlations -- where conventional pair-product wave functions are expected to fail.

\acknowledgements

M.L. acknowledges support from the Swiss National Science Foundation through a Consolidator Grant (iTQC, TMCG-2\_213805). I.L. and A.G.S. acknowledge support from the Simons Foundation in the framework of the call ``Centers of Excellence in Ukraine'', grant No.~SFI-PD-COE-00032628. D.I.B. was supported by Army Research Office (ARO) (grant W911NF-23-1-0288; program manager Dr.~James Joseph). The views and conclusions contained in this document are those of the authors and should not be interpreted as representing the official policies, either expressed or implied, of ARO, or the U.S. Government. The U.S. Government is authorized to reproduce and distribute reprints for Government purposes notwithstanding any copyright notation herein.
Claude Code (Anthropic) assisted with code debugging, numerical verification, and figure preparation. All outputs were reviewed by the authors, who bear full responsibility for the correctness of the results.

\section*{Data Availability}
The data supporting the findings of this study, including trained model checkpoints and the scripts used to generate all figures, are available as ancillary files accompanying the arXiv preprint.

\appendix
\section{KAN layers: construction and comparison}\label{App:Kan layers}

In this work we compared five families of KAN layers within the same variational pipeline, keeping the Deep Sets architecture, the cusp prefactor, and all training hyperparameters identical across variants. The five families differ only in how the univariate edge functions $\varphi_{j,i}(x)$ are parametrized.

(i)~\emph{SplineKAN}~\cite{liu2025kankolmogorovarnoldnetworks}: a fixed uniform grid of $G=3$ intervals on $[-1,1]$ with cubic ($k=3$) B-splines, giving six basis functions per edge; the knot positions are fixed throughout training and only the spline coefficients are optimized.

(ii)~\emph{PRKAN}~\cite{ta2025prkanparameterreducedkolmogorovarnoldnetworks} (parameter-reduced radial-basis-function KAN): each edge function is a sum of $k=3$ Gaussian RBF kernels whose centers and widths are shared across all output neurons of a given layer, reducing the effective parameter count relative to a full per-edge spline parametrization; unlike the spline variant, the RBF centers and widths are trainable and are updated alongside the network weights.

(iii)~\emph{SineKAN}~\cite{reinhardt2024sinekan}: each edge function is a finite Fourier series, $\varphi(x) = \sum_k a_k \sin(k x + \phi_k)$, with jointly optimized amplitudes and phases.

(iv)~\emph{ModifiedChebyKAN}: edge functions are expanded in a modified Chebyshev polynomial basis~\cite{sidharth2024chebykan}, providing smooth global approximations on a bounded interval.

(v)~\emph{LeanKAN}~\cite{koenig2025leankan}: a lightweight KAN variant designed to reduce parameter count while maintaining expressivity.

Among these five, the PRKAN layer provided the best overall balance of expressivity, optimization stability, and parameter efficiency across all benchmarks studied. Each layer family was implemented with its own layer widths, chosen so that the total trainable parameter count is approximately 1200 for all variants (see also Table~\ref{tab:KANs}). All counts include both the one-body and pair Deep Sets. PRKAN's shared-basis structure reduces the per-edge parameter count relative to SplineKAN while achieving the same total through a wider layer architecture, and the reduced per-edge degrees of freedom improve conditioning.
\begin{table}[h]
\centering
\begin{tabular}{lll r}
\hline
Variant & $\phi$ widths & $\rho$ widths & Params \\
\hline
SplineKAN        & $[2,3,9]$   & $[9,4,1]$   & 1202 \\
PRKAN            & $[2,7,14]$  & $[14,8,1]$  & 1200 \\
SineKAN          & $[2,4,5]$   & $[5,5,1]$   & 1190 \\
ModifiedChebyKAN & $[2,6,9]$   & $[9,5,1]$   & 1202 \\
LeanKAN          & $[2,4,13]$  & $[13,6,1]$  & 1200 \\
\hline
\end{tabular}
\caption{Architectures of the five KAN variants used in the comparison. All models use the same Deep Sets structure with one-body and pair sub-networks; parameter counts include both.}\label{tab:KANs}
\end{table}

We therefore recommend PRKAN as the default layer choice for continuous-space bosonic problems of the type considered here. By contrast, the SineKAN layer proved comparatively ill-conditioned: simultaneous optimization of amplitude, frequency, and phase for each sinusoidal mode leads to a highly nonconvex loss surface, and we observed frequent failure modes in which frequency parameters drift to degenerate values. We further found that the adaptive spline-grid update mechanism did not yield a systematic advantage over a simpler fixed-grid setup in the benchmarks considered, so we do not recommend it as a default.

A key advantage of KAN-based NQS over generic MLP-based approaches is interpretability: because each edge carries an explicit one-dimensional function, the internal structure of a trained network can be inspected directly~\cite{liu2025kankolmogorovarnoldnetworks}, a capability absent in dense MLP ans\"atze. We exploit this by performing a singular-value decomposition (SVD) of the learned weight matrices in each spline layer. 
For both the small SplineKAN model ($\phi\colon [2,3,9]$, $\rho\colon [9,4,1]$; 1202 trainable parameters) and the tiny SplineKAN model ($\phi\colon [2,3,4]$, $\rho\colon [4,1]$; 368 trainable parameters in one dimension), the singular-value spectra decay markedly rather than remaining flat, indicating that the effective rank of the learned representation is substantially smaller than the nominal parameter count. 
This hierarchy motivates low-rank compression or pruning as natural follow-up strategies~\cite{liu2025kankolmogorovarnoldnetworks}.
Physically, the rapid spectral decay reveals that a compact low-rank core encodes the dominant collective behavior of the many-body state, while subleading singular modes capture size-dependent corrections --- a structure that is qualitatively invisible in dense-network NQS and provides direct insight into how the wave function organizes its description of many-body correlations.

The main limitation of the present architecture is that the pairwise embedding scales as $O(N^2)$ in both memory and forward-pass cost since the input to $\phi$ consists of all $N(N-1)/2$ distinct pair differences, and this will become the dominant computational bottleneck for large particle numbers. The low effective rank identified by the SVD analysis motivates several natural mitigation strategies: low-rank factorization of the weight matrices, message-passing or equivariant graph-network architectures that preserve permutation symmetry at reduced cost~\cite{pescia2023mpnqs}, and hierarchical coarse-graining of the pair sums.
These directions offer a promising route toward extending the present approach to larger systems while preserving the bosonic exchange symmetry.

\bibliography{references_kan}

@article{carleo2017nqs,
  author = {Carleo, Giuseppe and Troyer, Matthias},
  title = {Solving the quantum many-body problem with artificial neural networks},
  journal = {Science},
  volume = {355},
  number = {6325},
  pages = {602--606},
  year = {2017},
  doi = {10.1126/science.aag2302},
  url = {http://dx.doi.org/10.1126/science.aag2302}
}

@article{Bloch2008,
  author    = {Bloch, Immanuel and Dalibard, Jean and Zwerger, Wilhelm},
  title     = {Many-body physics with ultracold gases},
  journal   = {Reviews of Modern Physics},
  volume    = {80},
  number    = {3},
  pages     = {885--964},
  year      = {2008},
  doi       = {10.1103/RevModPhys.80.885},
}

@article{Bloch2012,
  author    = {Bloch, Immanuel and Dalibard, Jean and Nascimb{\`{e}}ne, Sylvain},
  title     = {Quantum simulations with ultracold quantum gases},
  journal   = {Nature Physics},
  volume    = {8},
  number    = {4},
  pages     = {267--276},
  year      = {2012},
  doi       = {10.1038/nphys2259},
}

@article{Browaeys2020,
  author    = {Browaeys, Antoine and Lahaye, Thierry},
  title     = {Many-body physics with individually controlled
               {R}ydberg atoms},
  journal   = {Nature Physics},
  volume    = {16},
  number    = {2},
  pages     = {132--142},
  year      = {2020},
  doi       = {10.1038/s41567-019-0733-z},
}

@article{Blatt2012,
  author    = {Blatt, Rainer and Roos, Christian F.},
  title     = {Quantum simulations with trapped ions},
  journal   = {Nature Physics},
  volume    = {8},
  number    = {4},
  pages     = {277--284},
  year      = {2012},
  doi       = {10.1038/nphys2252},
}

@article{Greiner2002,
  author    = {Greiner, Markus and Mandel, Olaf and Esslinger, Tilman
               and H{\"a}nsch, Theodor W. and Bloch, Immanuel},
  title     = {Quantum phase transition from a superfluid to a {Mott}
               insulator in a gas of ultracold atoms},
  journal   = {Nature},
  volume    = {415},
  number    = {6867},
  pages     = {39--44},
  year      = {2002},
  doi       = {10.1038/415039a},
}

@article{Altman2004,
  author    = {Altman, Ehud and Demler, Eugene and Lukin, Mikhail D.},
  title     = {Probing many-body states of ultracold atoms via noise correlations},
  journal   = {Physical Review A},
  volume    = {70},
  number    = {1},
  pages     = {013603},
  year      = {2004},
  doi       = {10.1103/PhysRevA.70.013603},
}

@article{Folling2005,
  author    = {F{\"o}lling, Simon and Gerbier, Fabrice and Widera, Artur
               and Mandel, Olaf and Gericke, Tatjana and Bloch, Immanuel},
  title     = {Spatial quantum noise interferometry in expanding
               ultracold atom clouds},
  journal   = {Nature},
  volume    = {434},
  number    = {7032},
  pages     = {481--484},
  year      = {2005},
  doi       = {10.1038/nature03500},
}

@article{Lange2024,
  author    = {Lange, Hannah and {Van de Walle}, Anka and Abedinnia, Atiye
               and Bohrdt, Annabelle},
  title     = {From architectures to applications: {A} review of neural
               quantum states},
  journal   = {Quantum Science and Technology},
  volume    = {9},
  number    = {4},
  pages     = {040501},
  year      = {2024},
  doi       = {10.1088/2058-9565/ad7168},
}

@article{Kim2024,
  author    = {Kim, Jane and Pescia, Gabriel and Fore, Bryce and Nys, Jannes
               and Carleo, Giuseppe and Gandolfi, Stefano
               and Hjorth-Jensen, Morten and Lovato, Alessandro},
  title     = {Neural-network quantum states for ultra-cold {Fermi} gases},
  journal   = {Communications Physics},
  volume    = {7},
  number    = {1},
  pages     = {148},
  year      = {2024},
  doi       = {10.1038/s42005-024-01613-w},
}

@article{pescia2022periodic,
  author = {Pescia, Gabriel and Han, Jiequn and Lovato, Alessandro and Lu, Jianfeng and Carleo, Giuseppe},
  title = {Neural-network quantum states for periodic systems in continuous space},
  journal = {Physical Review Research},
  volume = {4},
  number = {2},
  pages = {023138},
  year = {2022},
  doi = {10.1103/PhysRevResearch.4.023138},
  url = {http://dx.doi.org/10.1103/PhysRevResearch.4.023138}
}

@article{Carleo2017tVMC,
  author    = {Carleo, Giuseppe and Cevolani, Lorenzo
               and Sanchez-Palencia, Laurent and Holzmann, Markus},
  title     = {Unitary dynamics of strongly interacting {B}ose gases
               with the time-dependent variational {M}onte {C}arlo
               method in continuous space},
  journal   = {Physical Review X},
  volume    = {7},
  number    = {3},
  pages     = {031026},
  year      = {2017},
  doi       = {10.1103/PhysRevX.7.031026},
}

@misc{ta2025prkanparameterreducedkolmogorovarnoldnetworks,
      title={{PRKAN: Parameter-Reduced Kolmogorov-Arnold Networks}}, 
      author={Hoang-Thang Ta and Duy-Quy Thai and Anh Tran and Grigori Sidorov and Alexander Gelbukh},
      year={2025},
      eprint={2501.07032},
      archivePrefix={arXiv},
      primaryClass={cs.LG},
      url={https://arxiv.org/abs/2501.07032}, 
}

@inproceedings{Zaheer2017,
  author    = {Zaheer, Manzil and Kottur, Satwik and Ravanbakhsh, Siamak
               and Poczos, Barnabas and Salakhutdinov, Ruslan
               and Smola, Alexander},
  title     = {Deep Sets},
  booktitle = {Advances in Neural Information Processing Systems},
  volume    = {30},
  year      = {2017},
  url       = {https://arxiv.org/abs/1703.06114},
}

@article{Martyn_2023,
  title = {Variational Neural-Network Ansatz for Continuum Quantum Field Theory},
  author = {Martyn, John M. and Najafi, Khadijeh and Luo, Di},
  journal = {Phys. Rev. Lett.},
  volume = {131},
  issue = {8},
  pages = {081601},
  numpages = {7},
  year = {2023},
  month = {Aug},
  publisher = {American Physical Society},
  doi = {10.1103/PhysRevLett.131.081601},
  url = {https://link.aps.org/doi/10.1103/PhysRevLett.131.081601}
}

@article{Kato_cusp,
author = {Kato, Tosio},
title = {On the eigenfunctions of many-particle systems in quantum mechanics},
journal = {Communications on Pure and Applied Mathematics},
volume = {10},
number = {2},
pages = {151-177},
doi = {10.1002/cpa.3160100201},
year = {1957}
}

@article{Verstraete2010,
  title = {Continuous Matrix Product States for Quantum Fields},
  author = {Verstraete, F. and Cirac, J. I.},
  journal = {Phys. Rev. Lett.},
  volume = {104},
  issue = {19},
  pages = {190405},
  numpages = {4},
  year = {2010},
  month = {May},
  publisher = {American Physical Society},
  doi = {10.1103/PhysRevLett.104.190405},
  url = {https://link.aps.org/doi/10.1103/PhysRevLett.104.190405}
}

@article{Haegeman_2013,
  title = {Calculus of continuous matrix product states},
  author = {Haegeman, Jutho and Cirac, J. Ignacio and Osborne, Tobias J. and Verstraete, Frank},
  journal = {Phys. Rev. B},
  volume = {88},
  issue = {8},
  pages = {085118},
  numpages = {21},
  year = {2013},
  month = {Aug},
  publisher = {American Physical Society},
  doi = {10.1103/PhysRevB.88.085118},
  url = {https://link.aps.org/doi/10.1103/PhysRevB.88.085118}
}

@article{jastrowmany,
  title = {Many-Body Problem with Strong Forces},
  author = {Jastrow, Robert},
  journal = {Phys. Rev.},
  volume = {98},
  issue = {5},
  pages = {1479--1484},
  numpages = {0},
  year = {1955},
  month = {Jun},
  publisher = {American Physical Society},
  doi = {10.1103/PhysRev.98.1479},
  url = {https://link.aps.org/doi/10.1103/PhysRev.98.1479}
}

@article{Sutherland1971,
  author    = {Sutherland, Bill},
  title     = {Quantum many-body problem in one dimension: Ground state},
  journal   = {Journal of Mathematical Physics},
  volume    = {12},
  number    = {2},
  pages     = {246--250},
  year      = {1971},
  doi       = {10.1063/1.1665584},
}

@article{Sutherland1971b,
  author    = {Sutherland, Bill},
  title     = {Exact results for a quantum many-body problem
               in one dimension},
  journal   = {Physical Review A},
  volume    = {4},
  number    = {5},
  pages     = {2019--2021},
  year      = {1971},
  doi       = {10.1103/PhysRevA.4.2019},
}

@book{Sutherland2004,
  author    = {Sutherland, Bill},
  title     = {Beautiful Models: 70 Years of Exactly Solved
               Quantum Many-Body Problems},
  publisher = {World Scientific},
  address   = {Singapore},
  year      = {2004},
  isbn      = {978-981-238-897-9},
}

@article{mcmillan,
  title = {Ground State of Liquid {${\mathrm{He}}^{4}$}},
  author = {McMillan, W. L.},
  journal = {Phys. Rev.},
  volume = {138},
  issue = {2A},
  pages = {A442--A451},
  numpages = {0},
  year = {1965},
  month = {Apr},
  publisher = {American Physical Society},
  doi = {10.1103/PhysRev.138.A442},
  url = {https://link.aps.org/doi/10.1103/PhysRev.138.A442}
}

@article{Ceperley,
  title = {Path integrals in the theory of condensed helium},
  author = {Ceperley, D. M.},
  journal = {Rev. Mod. Phys.},
  volume = {67},
  issue = {2},
  pages = {279--355},
  numpages = {0},
  year = {1995},
  month = {Apr},
  publisher = {American Physical Society},
  doi = {10.1103/RevModPhys.67.279},
  url = {https://link.aps.org/doi/10.1103/RevModPhys.67.279}
}

@misc{liu2025kankolmogorovarnoldnetworks,
      title={{KAN: Kolmogorov-Arnold Networks}}, 
      author={Ziming Liu and Yixuan Wang and Sachin Vaidya and Fabian Ruehle and James Halverson and Marin Soljačić and Thomas Y. Hou and Max Tegmark},
      year={2025},
      eprint={2404.19756},
      archivePrefix={arXiv},
      primaryClass={cs.LG},
      url={https://arxiv.org/abs/2404.19756}, 
}

@article{Kolmogorov1957,
  author    = {Kolmogorov, Andrei N.},
  title     = {On the representation of continuous functions of many
               variables by superposition of continuous functions of one
               variable and addition},
  journal   = {Doklady Akademii Nauk SSSR},
  volume    = {114},
  pages     = {953--956},
  year      = {1957},
}

@article{Arnold1957,
  author    = {Arnold, Vladimir I.},
  title     = {On functions of three variables},
  journal   = {Doklady Akademii Nauk SSSR},
  volume    = {114},
  pages     = {679--681},
  year      = {1957},
}

@article{Shamim2025,
  title = {Probing quantum spin systems with Kolmogorov-Arnold neural network quantum states},
  author = {Shamim, Mahmud Ashraf and Reinhardt, Eric A. F. and Chowdhury, Talal Ahmed and Gleyzer, Sergei and Araujo, Paulo T.},
  journal = {Phys. Rev. B},
  volume = {113},
  issue = {4},
  pages = {045157},
  numpages = {18},
  year = {2026},
  month = {Jan},
  publisher = {American Physical Society},
  doi = {10.1103/3sxm-rwb2},
  url = {https://link.aps.org/doi/10.1103/3sxm-rwb2}
}

@article{Bedaque2025,
  title = {Kolmogorov-Arnold wavefunctions},
  author = {Bedaque, Paulo F. and Cigliano, Jacob and Kumar, Hersh and Paul, Srijit and Rajawat, Suryansh},
  journal = {Phys. Rev. C},
  volume = {112},
  issue = {5},
  pages = {054002},
  numpages = {8},
  year = {2025},
  month = {Nov},
  publisher = {American Physical Society},
  doi = {10.1103/zj4l-h6nv},
  url = {https://link.aps.org/doi/10.1103/zj4l-h6nv}
}

@misc{Bedaque2025b,
      title={Trapped Fermions Through {Kolmogorov-Arnold} Wavefunctions}, 
      author={Paulo F. Bedaque and Jacob Cigliano and Hersh Kumar and Srijit Paul and Suryansh Rajawat},
      year={2025},
      eprint={2512.07800},
      archivePrefix={arXiv},
      primaryClass={nucl-th},
      url={https://arxiv.org/abs/2512.07800}, 
}

@book{Allen1987,
  author    = {Allen, Michael P. and Tildesley, Dominic J.},
  title     = {Computer Simulation of Liquids},
  publisher = {Clarendon Press},
  address   = {Oxford},
  year      = {1987},
  isbn      = {978-0-19-855645-9},
}

@book{Frenkel2002,
  author    = {Frenkel, Daan and Smit, Berend},
  title     = {Understanding Molecular Simulation:
               From Algorithms to Applications},
  edition   = {2nd},
  publisher = {Academic Press},
  address   = {San Diego},
  year      = {2002},
  isbn      = {978-0-12-267351-1},
}

@article{Johnson2009,
  author    = {Johnson, P. R. and Tiesinga, E. and Porto, J. V.
               and Williams, C. J.},
  title     = {Effective three-body interactions of neutral bosons
               in optical lattices},
  journal   = {New Journal of Physics},
  volume    = {11},
  number    = {9},
  pages     = {093022},
  year      = {2009},
  doi       = {10.1088/1367-2630/11/9/093022},
}

@article{Will2010,
  author    = {Will, Sebastian and Best, Thorsten and Schneider, Ulrich
               and Hackerm{\"u}ller, Lucia and L{\"u}hmann, Dirk-S{\"o}ren
               and Bloch, Immanuel},
  title     = {Time-resolved observation of coherent multi-body
               interactions in quantum phase revivals},
  journal   = {Nature},
  volume    = {465},
  number    = {7295},
  pages     = {197--201},
  year      = {2010},
  doi       = {10.1038/nature09036},
}

@article{Daley2014,
  title = {Effective three-body interactions via photon-assisted tunneling in an optical lattice},
  author = {Daley, Andrew J. and Simon, Jonathan},
  journal = {Phys. Rev. A},
  volume = {89},
  issue = {5},
  pages = {053619},
  numpages = {11},
  year = {2014},
  month = {May},
  publisher = {American Physical Society},
  doi = {10.1103/PhysRevA.89.053619},
  url = {https://link.aps.org/doi/10.1103/PhysRevA.89.053619}
}

@misc{Samajdar2026,
      title={Three-body interactions in {Rydberg} lattices}, 
      author={Rhine Samajdar and Mikhail D. Lukin and Valentin Walther},
      year={2026},
      eprint={2604.11870},
      archivePrefix={arXiv},
      primaryClass={cond-mat.quant-gas},
      url={https://arxiv.org/abs/2604.11870}
}

@Article{netket3:2022,
    title={NetKet 3: Machine Learning Toolbox for Many-Body Quantum Systems},
    author={Filippo Vicentini and Damian Hofmann and Attila Szabó and Dian Wu and Christopher Roth and Clemens Giuliani and Gabriel Pescia and Jannes Nys and Vladimir Vargas-Calderón and Nikita Astrakhantsev and Giuseppe Carleo},
    journal={SciPost Phys. Codebases},
    pages={7},
    year={2022},
    publisher={SciPost},
    doi={10.21468/SciPostPhysCodeb.7},
    url={https://scipost.org/10.21468/SciPostPhysCodeb.7}
}

@article{netket2:2019,
    title={NetKet: A machine learning toolkit for many-body quantum systems},
    author={Carleo, Giuseppe and Choo, Kenny and Hofmann, Damian and Smith, James ET and Westerhout, Tom and Alet, Fabien and Davis, Emily J and Efthymiou, Stavros and Glasser, Ivan and Lin, Sheng-Hsuan and Mauri, Marta and Mazzola, Guglielmo and Pereira, Christian B and Vicentini, Filippo},
    journal={SoftwareX},
    volume={10},
    pages={100311},
    year={2019},
    publisher={Elsevier},
    doi={10.1016/j.softx.2019.100311},
    url={https://www.sciencedirect.com/science/article/pii/S2352711019300974}
}

@article{Sorella1998,
  author  = {Sorella, Sandro},
  title   = {Green Function {M}onte {C}arlo with Stochastic Reconfiguration},
  journal = {Phys. Rev. Lett.}, volume = {80}, pages = {4558}, year = {1998},
  doi     = {10.1103/PhysRevLett.80.4558}}

@article{Sorella2007,
  author  = {Sorella, Sandro and Casula, Michele and Rocca, Dario},
  title   = {Weak binding between two aromatic rings: Feeling the van der {W}aals
             attraction by quantum {M}onte {C}arlo methods},
  journal = {J. Chem. Phys.}, volume = {127}, pages = {014105}, year = {2007},
  doi     = {10.1063/1.2746035}}

@article{reinhardt2024sinekan,
  title         = {{SineKAN}: {Kolmogorov}--{Arnold} Networks Using Sinusoidal Activation Functions},
  author        = {Reinhardt, E. A. F. and Dinesh, P. R. and Nguyen, H. V. and Gleyzer, S.},
  year          = {2024},
  journal = {Front. Artif. Intell.}, 
  volume = {7},
  pages = {1462952},
  DOI={10.3389/frai.2024.1462952}
}

@misc{sidharth2024chebykan,
  title         = {Chebyshev Polynomial-Based {Kolmogorov}--{Arnold} Networks:
                   An Efficient Architecture for Nonlinear Function Approximation},
  author        = {{Sidharth SS} and {Keerthana AR} and {Gokul R} and {Anas KP}},
  year          = {2024},
  eprint        = {2405.07200},
  archivePrefix = {arXiv},
  primaryClass  = {cs.LG},
  doi           = {10.48550/arXiv.2405.07200}
}

@misc{koenig2025leankan,
  title         = {{LeanKAN}: A Parameter-Lean {Kolmogorov}--{Arnold} Network Layer
                   with Improved Memory Efficiency and Convergence Behavior},
  author        = {Koenig, Benjamin C. and Kim, Suyong and Deng, Sili},
  year          = {2025},
  eprint        = {2502.17844},
  archivePrefix = {arXiv},
  primaryClass  = {cs.LG},
  doi           = {10.48550/arXiv.2502.17844}
}

@article{pescia2023mpnqs,
  title   = {Message-Passing Neural Quantum States for the Homogeneous Electron Gas},
  author  = {Pescia, Gabriel and Nys, Jannes and Kim, Jane and Lovato, Alessandro
             and Carleo, Giuseppe},
  journal = {Phys. Rev. B},
  volume  = {110},
  pages   = {035108},
  year    = {2024},
  doi     = {10.1103/PhysRevB.110.035108},
  eprint  = {2305.07240},
  archivePrefix = {arXiv}
}

\end{document}